\documentclass[aps,pre,reprint, amsmath, amssymb,superscriptaddress]{revtex4-2}

\usepackage{bm}
\newcommand{\beq}{\begin{equation}}
\newcommand{\eeq}{\end{equation}}

\usepackage{graphicx,tikz,placeins}
\usepackage{mathrsfs}
\usepackage{amsmath,amssymb,amsfonts,amsthm,physics}
\usepackage{color}
\usepackage{float}
\usepackage{times,txfonts}
\usepackage{nicefrac}
\usepackage{lipsum}
\usepackage{pifont}
\usepackage[colorlinks=true,linkcolor=blue,urlcolor=blue,citecolor=blue,pdfusetitle]{hyperref}
\usepackage{enumerate}\usepackage[normalem]{ulem}
\usepackage{soul}

\DeclareMathOperator{\sign}{sign}
\definecolor{RED}{rgb}{1,0,0} 

\newcommand{\bp}{\bm{p}}            
\newcommand{\bpi}{\bm{\pi}}         
\newcommand{\bu}{\bm{u}}            
\newcommand{\bc}{\bm{c}}            
\newcommand{\bv}{\bm{v}}            
\newcommand{\bvt}{\tilde{\bm{v}}}   
\newcommand{\bG}{\bm{G}}            
\newcommand{\bR}{\bm{R}}            
\newcommand{\pprec}{\prec_{\bpi}}   

\newtheorem{theorem}{Theorem}

\graphicspath{{Figures/}}

\begin{document}

\title{Nonlinear Relaxation Clocks and the Mpemba Effect}

\author{Jonas Berx}
\affiliation{Niels Bohr Institute, University of Copenhagen, Blegdamsvej 17, 2100 Copenhagen, Denmark}

\author{Tan Van Vu}
\affiliation{Center for Gravitational Physics and Quantum Information, Yukawa Institute for Theoretical Physics, Kyoto University, Kitashirakawa Oiwakecho, Sakyo-ku, Kyoto 606-8502, Japan}

\author{Carlos E. Fiore}
\affiliation{Universidade de São Paulo,
Instituto de Física,
Rua do Matão, 1371, 05508-090
São Paulo, SP, Brazil}

\date{\today}

\begin{abstract}
    The Mpemba effect, in which a system prepared farther from its steady state relaxes toward it faster than one prepared closer, has emerged as a ubiquitous feature of anomalous relaxation. Many systems of interest are nonlinear, yet an exact theory of the effect has so far been available only for linear dynamics. Here we derive an exact necessary-and-sufficient criterion for the thermomajorization Mpemba effect in fully nonlinear master equations, for relaxation to equilibrium and nonequilibrium steady states alike, subsuming known criteria as limiting cases. The criterion reveals a competition between two relaxation features: a nonlinear clock and phase assigned to each preparation by a Koopman eigenfunction, and a geometric cost set by the steady state and the orientation of its slowest relaxation mode. This competition determines whether the initial ordering is reversed simultaneously in every monotone. For driven spiral steady states, the rotating phase gives rise to recurrent Mpemba windows with no equilibrium counterpart. An exactly solvable chemical reaction network shows how catalyst memory produces nonequilibrium Mpemba effects that linear theory misses. 
\end{abstract}

\maketitle

A hot system that cools faster than a warm one is the hallmark of
the Mpemba effect, first reported for freezing water~\cite{mpemba1969cool}.
Beyond temperature, the effect becomes a general statement about relaxation: a preparation that starts farther from a steady state can approach it faster~\cite{lu2017nonequilibrium,PhysRevX.9.021060,teza2026speedups}. This makes it both a probe of how initial conditions shape relaxation and a means of
accelerating it, from faster cooling of a colloidal particle~\cite{kumar2020exponentially} to state  preparation~\cite{westhoff2025bec}, battery discharge~\cite{Medina2025} and many-body speedups~\cite{resetting2026} in quantum settings. Such \emph{anomalous relaxation} has been observed in colloidal and levitated-particle experiments~\cite{kumar2020exponentially,tian2025energy},
trapped-ion and quantum-simulator
platforms~\cite{Shapira2024,Joshi2024,zhang2025observation}, and predicted in a
broad range of many-body, active, and driven
systems~\cite{lasanta2017hotter,santos2020mpemba,kikuchi2026sheared,holtzman2022landau,ghosh2025simulations,pomares2026unraveling,blom2026strong,macroscopic2026,biswas2025active,biswas2025abp,antonov2025frictional,cheruvary2026kinesin},
as well as in quantum
systems~\cite{carollo2021exponentially,chatterjee2023multiple,Moroder2024,nava2024mpemba,Rylands2024,Turkeshi2025,Strachan2025,Medina2025,westhoff2025bec,Zhang2026,ulcakar2026conserved,nava2025pontus,nava2025dynamical,resetting2026,ares2025quantum}.
Stating that a preparation starts ``farther'' from the steady state yet arrives ``first'' presupposes a notion of distance, and this choice is far from unique. Thermodynamic observables such as the temperature~\cite{lasanta2017hotter,santos2020mpemba} or the free energy~\cite{Moroder2024} have been used, as well as distance measures such as the total variation distance~\cite{kumar2020exponentially}, the Kullback--Leibler divergence~\cite{lu2017nonequilibrium}, or the overlap with the slowest mode of the dynamics~\cite{lu2017nonequilibrium,PhysRevX.9.021060}.

This freedom is not innocuous: different measures evaluated for the same pair of preparations can disagree on whether a Mpemba effect occurs at all~\cite{teza2026speedups,van2025thermomajorization,Summer2026}. For linear Markov dynamics with detailed balance, thermomajorization, a concept from the resource theory of thermodynamics~\cite{ruch1976principle,horodecki2013fundamental,brandao2015second,lostaglio2019introductory}, resolves this ambiguity~\cite{van2025thermomajorization,Summer2026,correlations2025,operation2026}: the hot preparation must become closer than the warm one in every monotone simultaneously. The resulting thermomajorization Mpemba effect (TMME) is independent of the particular monotone used to quantify distance. 

This resolution, however, is restricted to linear dynamics with detailed balance, whereas many physical systems are nonlinear, driven, or both. Interactions make transition rates depend on the state itself, as in granular gases~\cite{lasanta2017hotter,kikuchi2026sheared}, mean-field collective spin systems~\cite{herpich,holtzman2022landau,Forao2026}, and chemical reaction networks~\cite{rao2016nonequilibrium,hatakeyama2024}, while driving breaks detailed balance and relaxation proceeds towards a nonequilibrium steady state (NESS)~\cite{biswas2025active,cheruvary2026kinesin}. In both cases, the overlap of the initial state with the slowest relaxation mode---the quantity on which Mpemba predictions usually rest~\cite{lu2017nonequilibrium,PhysRevX.9.021060}---loses its predictive power. For nonlinear dynamics, this overlap is defined only
through the linearisation around the steady state, whereas Mpemba preparations
typically start far from it. Around a NESS, moreover, the slowest modes can form complex-conjugate pairs, so that relaxation curves cross repeatedly~\cite{biswas2025active,chatterjee2023multiple} and no single overlap coefficient decides the outcome. An exact criterion for either class of systems has so far been lacking.

In this Letter, we close this gap. We show that the TMME admits an exact
characterisation beyond the linear, equilibrium setting, holding for nonlinear dynamics relaxing to a NESS and for preparations far outside the linearisable neighbourhood of the steady state. Each preparation is characterised by just two numbers: a nonlinear clock, which records how far it has advanced along its relaxation, and a phase, which records the direction from which it approaches the steady state. Both follow from an eigenfunction of the Koopman operator~\cite{koopman1931hamiltonian,mezic2005spectral,MAUROY201319}, valid on
the whole basin of attraction. Whether a hot preparation overtakes a warm one in every monotone is then a race against a fixed geometric cost set by the steady state and the phase lag: the hot preparation prevails whenever its head start on the clock exceeds that cost.

This single criterion gives necessary and sufficient conditions for the TMME, predicts recurrent Mpemba windows around driven steady states, and contains most known classes of Mpemba effects as limiting cases. It requires no time integration and thus identifies in advance which preparations relax faster, opening a route to accelerating relaxation by design in chemical reaction networks, collective systems, and other driven settings. As an illustration, an exactly solvable chemical reaction network shows how the memory of a catalyst produces nonequilibrium Mpemba effects that linear theory forbids.

\begin{figure*}
    \centering
    \includegraphics[width=\linewidth]{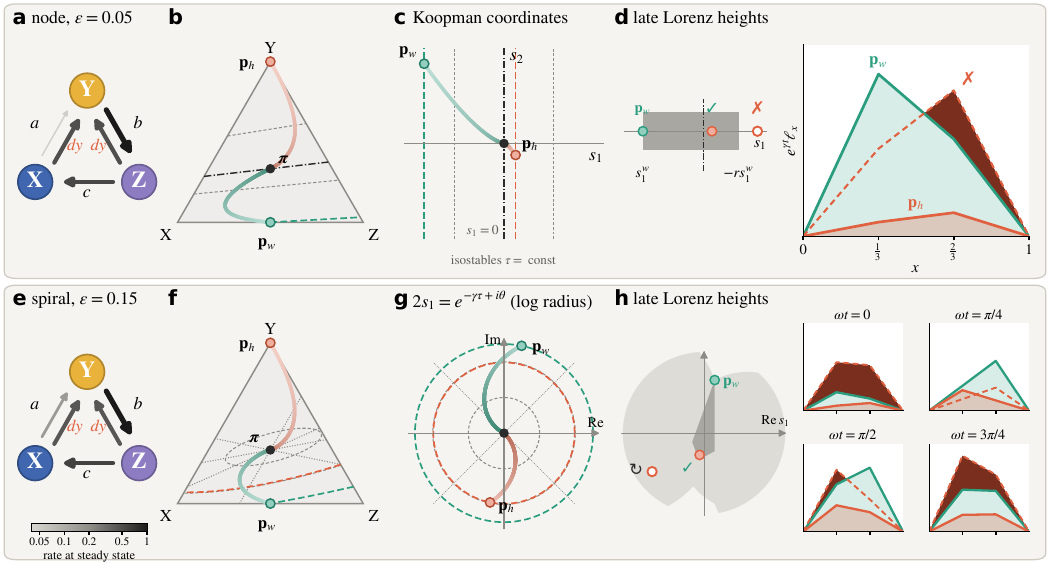}
    \caption{Koopman picture of the TMME for the autocatalytic three-state model, Eq.~\eqref{eq:autocatalytic_spiral_dynamics} with the rates of Eq.~\eqref{eq:spiral_rates}: a stable node at $\varepsilon=0.05$ (top) and a stable spiral at $\varepsilon=0.15$ (bottom). Coral: active hot preparation $\bp_h=(0,1,0)$; teal: catalyst-free warm preparation $\bp_w=(\frac12,0,\frac12)$; light to dark: increasing time. {\bf (a, e)}~Reaction network: the driven cycle $X\to Y\to Z\to X$ with $Y$-catalysed activation of $X$ and $Z$; colour (greyscale, logarithmic) and arrow width indicate the rate per molecule at the steady state. {\bf(b, f)}~Exact relaxation; dashed: isostables, dash-dotted: $s_1=0$, and dotted: isochrons. {\bf(c, g)}~The same trajectories in Koopman coordinates, where each coordinate decays exponentially (c) and $2s_1$ contracts while rotating uniformly (g); panel (g) uses a logarithmic radial scale. {\bf(d, h)}~(left) Mpemba partners of $\bp_w$ (dark grey) and recurrent windows (light grey) in the $s_1$ plane; (right) late Lorenz heights, Eq.~\eqref{eq:late}. Hollow markers: candidates whose late Lorenz heights (right) exceed those of $\bp_w$ (dark red) permanently (\ding{55}) or during part of each period ($\circlearrowleft$, with the $\Delta$ and $q_\infty$ of the second example pair). (h, right)~four phases, $\pi/4$ apart in $\omega t$.}
    \label{fig:koopman}
\end{figure*}


\textit{Setup.}---We consider a nonlinear master equation $\dot{\bp}=\bG(\bp)$ for a probability vector $\bp=(p_1,\dots,p_n)$, with transition rates that may depend on $\bp$. Let $\bpi$ be an exponentially stable steady state with basin of attraction $\mathcal{B}(\bpi)$, which need not satisfy detailed balance and can therefore be a NESS. We define the Lorenz height of $\bp$ relative to $\bpi$~\cite{van2025thermomajorization},
\begin{equation}
    \label{eq:lorenz}
    \ell_x(\bp)=\max_{\bc}\big\{\bc\cdot(\bp-\bpi):\,0\le c_k\le 1,\ \bc\cdot\bpi=x\big\},\quad x\in[0,1],
\end{equation}
as the largest excess probability that can be collected from states of total stationary weight $x$. It vanishes at $x=0,1$ and is piecewise linear in $x$, with kinks at partial sums of the $\pi_k$. If $\ell_x(\bp')\le\ell_x(\bp)$ for all $x$, we write $\bp'\pprec\bp$; equivalently, $\bp' = \mathsf{M}\bp$ and $\mathsf{M}\bpi = \bpi$ for a stochastic matrix $\mathsf{M}$~\cite{ruch1976principle,marshall2011inequalities,horodecki2013fundamental}, and we say that $\bp$ \emph{thermomajorizes} $\bp'$. Then $\bp'$ is no farther from $\bpi$ than $\bp$ in every monotone, i.e., in every function that cannot increase under stochastic maps that leave $\bpi$ invariant. At equilibrium, these monotones include generalised nonequilibrium free energies~\cite{brandao2015second,lostaglio2019introductory}; for linear dynamics relaxing to a NESS, the decay of the Kullback--Leibler divergence is the nonadiabatic entropy production~\cite{esposito2010a}. Two preparations with $\bp_w\pprec\bp_h$ at $t=0$ show a TMME~\cite{van2025thermomajorization} if $\bp_h(t)\pprec\bp_w(t)$ strictly for all $t$ beyond a finite $t^*$: the hot preparation overtakes the warm one in every monotone at once.

\textit{Koopman coordinates.}---In nonlinear dynamics, trajectories cannot generally be decomposed into a superposition of eigenmodes of the Jacobian, so the conventional slow-mode overlap no longer characterises their relaxation. Koopman theory circumvents this problem by following observables instead of states~\cite{koopman1931hamiltonian,mezic2005spectral,budisic2012applied,brunton2022modern}.Concretely, an observable $f$ evolves as $(U^tf)(\bp)=f(\varphi_t(\bp))$, with $\varphi_t$ the flow map and $U^t$ the Koopman operator, which is linear even when $\bG$ is not. Its eigenfunctions, known as Koopman eigenfunctions, provide natural coordinates for relaxation, since the principal ones $\{s_j\}$ obey
\begin{equation}
    \label{eq:eigenfunction}
    s_j\big(\varphi_t(\bp)\big)=e^{\lambda_j t}\,s_j(\bp),
\end{equation}
where $\lambda_j$ are the eigenvalues of the Jacobian $\mathsf{J}=\mathrm{D}\bm G(\bm\pi)$ on the tangent space of the simplex, i.e., for deviations $\bu = \bp - \bpi$ with $\sum_k u_k=0$. Close to $\bpi$, they reduce to the linear coordinates $s_j(\bp)\simeq\bvt_j\cdot(\bp-\bpi)$, with $\bvt_j$ the left eigenvectors of $\mathsf{J}$, while further away they continue these coordinates nonlinearly to the whole basin~\cite{MAUROY201319}. In practice, the Koopman eigenfunctions can be computed from a single trajectory by a Laplace average (see the Supplemental Material~\cite{SM}). In these coordinates, every trajectory contracts exponentially, and around a spiral also rotates uniformly, even though it is curved in probability space [Figs.~\ref{fig:koopman}(b,c),(f,g)].

Let $\lambda_1=-\gamma+i\omega$ be the slowest eigenvalue, which we assume to be simple, with right eigenvector $\bm v_1$ normalised by $\tilde{\bm v}_1\cdot\bm v_1=1$. For a stable node $\omega=0$, whereas for a stable spiral $\lambda_1$ and $\bar\lambda_1$ form the slowest pair. We write the slow amplitude in polar form, $s_1(\bp)=e^{-\gamma\tau(\bp)+i\theta(\bp)}$ with $\theta\in\{0,\pi\}$ for a node, and $2s_1(\bp)=e^{-\gamma\tau(\bp)+i\theta(\bp)}$ with $\theta\in[0,2\pi)$ for a spiral, where the factor of two accounts for the complex-conjugate pair. Since all other contributions decay faster than $e^{-\gamma t}$, at late times
\begin{equation}
    \label{eq:latedev}
    \varphi_t(\bp)-\bpi\simeq e^{-\gamma(t+\tau)}\,\bR(\omega t+\theta),\quad \bR(\phi)=\mathrm{Re}\big[\bv_1e^{i\phi}\big].
\end{equation}
Equation~\eqref{eq:eigenfunction} implies that $\tau$ advances at the same rate as physical time, $\tau(\varphi_t(\bp))=\tau(\bp)+t$. It therefore defines an intrinsic relaxation clock, known as the isostable time~\cite{MAUROY201319,wilson2016isostable}. Its level sets, the isostables, group preparations that are equally advanced along their relaxation (dashed in Fig.~\ref{fig:koopman}). Likewise, the phase advances as $\theta\to\theta+\omega t$, and its level sets are the isochrons [dotted in Figs.~\ref{fig:koopman}(f,g)]. For a node, $\theta$ only takes the values $0$ and $\pi$, which label the two sides of the strong stable manifold $s_1=0$ [dash-dotted in Figs.~\ref{fig:koopman}(b,c)], and we write $\sigma\equiv\sign s_1$. For linear dynamics, $s_1$ reduces to the slow-mode overlap $a_2$, whose magnitude and sign are encoded in $\tau$ and $\theta$; beyond linear dynamics, $s_1$, and hence $\tau$ and $\theta$, take over the role of $a_2$.

\textit{Late-time Lorenz curves.}---Since Lorenz heights are homogeneous of degree one in $\bp-\bpi$ and Lipschitz continuous \cite{SM}, Eq.~\eqref{eq:latedev} carries over to them, uniformly in $x$, i.e.,
\begin{equation}
    \label{eq:late}
    e^{\gamma t}\ell_x\big(\bp(t)\big)-e^{-\gamma\tau}H(x,\omega t+\theta)\to0,
\end{equation}
where $H(x,\phi)\equiv\ell_x\big(\bpi+\bR(\phi)\big)$. At late times, all Lorenz curves collapse onto a common shape $H$, fixed by the steady state and the orientation of its slowest relaxation mode. Preparations differ only through a rescaling set by $\tau$ and a phase shift set by $\theta$. For a node, only the two shapes $G_+=H(\cdot,0)$ and $G_-=H(\cdot,\pi)$ occur, which are mirror images of each other, $G_-(x)=G_+(1-x)$. For a spiral, the shape instead rotates with period $2\pi/\omega$ [Fig.~\ref{fig:koopman}(h)].

\textit{Mpemba criterion.}---The late-time comparison thus involves two copies of $H$, with amplitudes $e^{-\gamma\tau_{h,w}}$ and a constant phase lag $\Delta=\theta_h-\theta_w$. The hot preparation is closer to the steady state in every monotone if $e^{-\gamma\tau_h}H(x,\phi+\Delta)<e^{-\gamma\tau_w}H(x,\phi)$ for all $x\in(0,1)$ and every phase $\phi$ that the pair passes through. Dividing by $H>0$, this condition separates a factor $e^{-\gamma(\tau_h-\tau_w)}$, set by the head start $\gamma(\tau_h-\tau_w)$ of the hot preparation on the clock, from the ratio of the two shapes, which depends only on the steady state. The condition then requires $e^{-\gamma(\tau_h-\tau_w)}$ to lie below the smallest shape ratio,
\begin{equation}
    \label{eq:rho}
    \rho(\Delta)\equiv\min_{\phi\in\Phi}\,\min_{x\in(0,1)}\,\frac{H(x,\phi)}{H(x,\phi+\Delta)}\in(0,1],
\end{equation}
with $\Phi=\{0,\pi\}$ for a node and $\Phi=[0,2\pi)$ for a spiral. In other words, $\rho(\Delta)$ is the largest factor by which the late shape of $\bp_h$ can be scaled while still lying below that of $\bp_w$ at every phase. Our main result is then the following:

\begin{theorem}
\label{thm:tmme}
Let $\bpi$ be a stable node or a stable spiral steady state with a simple slowest eigenvalue (pair), and let $\bp_h,\bp_w\in\mathcal{B}(\bpi)$ with $\bp_w\pprec\bp_h$ at $t=0$, and $s_1(\bp_h),s_1(\bp_w)\neq0$. If
\begin{equation}
    \label{eq:criterion}
    \gamma\,(\tau_h-\tau_w)>\ln\frac{1}{\rho(\Delta)},
\end{equation}
then a permanent TMME occurs; if the reverse strict inequality holds, it does not.
\end{theorem}
In the proof~\cite{SM}, the nonlinear dynamics enters only through the Koopman eigenfunction $s_1$, and $\rho$ follows from $\bpi$ and $\bv_1$ alone. Since $|s_1|\propto e^{-\gamma \tau}$, with the same prefactor for both preparations, Eq.~\eqref{eq:criterion} can equivalently be written in terms of the amplitude ratio
\begin{equation}
    \label{eq:criterion_2}
    q_\infty \equiv \frac{|s_1(\bp_h)|}{|s_1(\bp_w)|} = e^{-\gamma (\tau_h - \tau_w)} <\rho(\Delta), \quad \Delta \equiv \arg{\frac{s_1(\bp_h)}{s_1(\bp_w)}}.
\end{equation}%

Theorem~\ref{thm:tmme} thus balances a head start on the clock, $\gamma(\tau_h-\tau_w)$, against the price of approaching $\bpi$ from a different direction, $\ln[1/\rho(\Delta)]\ge0$. For a node, $\Delta$ is either $0$ or $\pi$, and $\rho(\pi)=r\equiv\min_xG_+(x)/G_-(x)$, so that Eq.~\eqref{eq:criterion} reduces to
\begin{equation}
    \label{eq:node}
    \gamma(\tau_h-\tau_w)>\frac{1-\sigma_h\sigma_w}{2}\ln\frac1r.
\end{equation}%
Hence, on the same side of $s_1=0$, where $\sigma_h = \sigma_w$ and the r.h.s. of Eq.~\eqref{eq:node} vanishes, any head start suffices, whereas across it, where $\sigma_h = -\sigma_w$, the hot preparation must be ahead by more than $\ln(1/r)$ [grey band in Fig.~\ref{fig:koopman}(d)]. 

This result differs markedly from linear theory in several respects. Nonlinearity enters only through the clock: the price is fixed solely by the steady state and the orientation of the slowest relaxation mode, whereas the head start is set by $s_1$, which far from $\bpi$ can differ strongly from its linearisation $\bvt_1\cdot(\bp - \bpi)$. Linearised Mpemba criteria can therefore misjudge even the sign of the head start, as the example below shows. Preparations on the strong stable manifold have $\tau=\infty$ and relax faster than preparations with nonzero slow-mode amplitude, which is the strong Mpemba effect~\cite{PhysRevX.9.021060,kumar2020exponentially}.

This manifold is generally curved, and linear theory can only approximate it by a hyperplane. Around a spiral, $s_1=0$ imposes two real conditions, so the strong stable manifold has codimension two; for three states it is the point $\bm\pi$ alone, unless a symmetry protects it~\cite{blom2026strong,SM}. Finally, for a spiral, the Mpemba partners of $\bp_w$ fill the region $|s_1^h| < \rho(\theta_h - \theta_w)|s_1^w|$ of the complex $s_1$ plane [dark grey in Fig.~\ref{fig:koopman}(h)].

\textit{Recurrent Mpemba windows.}---Around a stable spiral, the late-time Lorenz shapes of two preparations rotate with the same frequency but retain a fixed phase lag $\Delta$. Their relative ordering can therefore oscillate periodically. In the late-time regime, $\bp_h$ is closer to $\bpi$ than $\bp_w$ in every monotone whenever $\mu(\omega t+\theta_w)>0$, with
\begin{equation}
    \label{eq:mu}
    \mu(\phi)\equiv\gamma(\tau_h-\tau_w)+\min_x\ln\frac{H(x,\phi)}{H(x,\phi+\Delta)}.
\end{equation}

We similarly define $\bar\rho(\Delta)$ by replacing the minimisation over $\phi$ in Eq.~\eqref{eq:rho} with a maximisation. A head start satisfying 
\begin{equation}
    \label{eq:recurrent_condition}
    \ln\frac{1}{\bar\rho(\Delta)}<\gamma(\tau_h-\tau_w)<\ln\frac{1}{\rho(\Delta)}
\end{equation}
then produces recurrent windows in which the hot preparation is closer in every monotone, while this simultaneous ordering is lost between windows. In terms of $q_\infty$, this condition can be compactly written as $\rho(\Delta) < q_\infty < \bar{\rho}(\Delta)$. Since $\bm R(\phi)$ is tangent to the simplex
and $\bm R(\phi+\pi) = -\bm R(\phi)$, the substitution $c_k \to 1 - c_k$ in the definition of $H$ gives $H(x,\phi+\pi) = H(1-x,\phi)$ and hence $\mu(\phi+\pi) = \mu(\phi)$, so these windows recur asymptotically with period $\pi/\omega$, twice per rotation [light grey in Fig.~\ref{fig:koopman}(h)].

Repeated crossings of individual distance measures have also been observed in driven systems~\cite{biswas2025active,chatterjee2023multiple}. Unlike those crossings, the present windows correspond to a simultaneous ordering in every monotone and are therefore measure-independent~\cite{SM}. Since $\bar{\rho}$ can exceed one, a hot preparation behind on the clock can still be closer in every monotone during certain time intervals. The windows are a purely nonequilibrium effect: for linear dynamics with detailed
balance, and for nonlinear gradient flows, the Jacobian at a stable fixed point has
a real spectrum and therefore cannot sustain
oscillations~\cite{maas2011gradient,mielke2011gradient}.

For a stable spiral, the late-time behaviour of two preparations $\bp_w,\,\bp_h$, with $\bp_w(0) \pprec \bp_h(0)$, can therefore be classified as follows: 
\begin{align}
        q_\infty &< \rho(\Delta) &\Rightarrow\qquad & \text{permanent TMME},\nonumber \\
        \rho(\Delta) < q_\infty &< \bar{\rho}(\Delta) &\Rightarrow\qquad & \text{recurrent TMME}, \\
        q_\infty &> \bar{\rho}(\Delta) &\Rightarrow\qquad & \text{no TMME}. \nonumber
\end{align}
For a stable node there are no recurrent windows, $\bar{\rho} = \rho$, and the TMME is either permanent or does not occur at all. The boundary cases ($q_\infty = \rho$ and $q_\infty = \bar{\rho}$) are marginal: the leading asymptotic contributions alone do not establish strict ordering, and the subleading Koopman modes must be considered.

Mpemba effects are typically classified by the linearity of the dynamics and the nature of the steady state, and Theorem~\ref{thm:tmme} contains the known late-time results of all four combinations as limiting cases. 

(i) The classic setting is linear dynamics relaxing to equilibrium, ranging from Markov chains and Fokker--Planck dynamics in one and two dimensions~\cite{lu2017nonequilibrium,PhysRevX.9.021060,degunther2022anomalous,PhysRevLett.125.110602,PhysRevResearch.3.043160,hayakawa2026bistable,liu2026wall,liu2026predicting} and underdamped particles~\cite{aharony2026underdamped} to many-body systems near equilibrium~\cite{pomares2026unraveling,benabdallah2026manybody} and the experiments with colloids and levitated particles~\cite{kumar2020exponentially,tian2025energy}. Here, $s_1 = a_2$, and Eq.~\eqref{eq:node} is the closed form of the thermomajorization criterion~\cite{van2025thermomajorization}, while necessary conditions on the rates~\cite{avitan2026necessary,pardhi2026mathematical}, bounds on crossing times~\cite{taye2026race}, and a no-Mpemba theorem for monotone dynamics~\cite{ohga2024microscopic} constrain this special case. Single distance metrics such as the total variation distance or smooth $f$-divergences are blind to the side of $s_1=0$ and report an effect for any positive head start, also below $\ln{(1/r)}$, where some monotone disagrees~\cite{SM}. 

(ii) Linear dynamics describing relaxation to a NESS arise in models of active particles~\cite{biswas2025active,biswas2025abp,antonov2025frictional} and molecular motors~\cite{cheruvary2026kinesin}. There, complex slow eigenvalues produce repeated crossings of single distances, the oscillatory Mpemba effect~\cite{biswas2025active}, which Theorem~\ref{thm:tmme} resolves into measure-independent permanent effects and windows. 

(iii) Nonlinear dynamics relaxing to equilibrium arise in mean-field, pair, and Ornstein--Uhlenbeck (quadratic) approximations of interacting spins~\cite{holtzman2022landau,blom2026strong,yaacoby2026rule}, and in kinetic theory with nonlinear drag~\cite{santos2020mpemba}. Linearised criteria then follow from the first-order expansion of $s_1$, and symmetry-protected strong effects hold exactly, because $s_1$ is odd under the symmetry~\cite{SM}. 

(iv) Lastly, nonlinear dynamics relaxing to a NESS describe driven granular gases and their moment closures~\cite{lasanta2017hotter,kikuchi2026sheared}, and the slow flow of weakly open many-body systems through generalised Gibbs ensembles~\cite{ulcakar2026conserved}: the nonlinear clock and phase fix the late-time order of every observable, and Theorem~\ref{thm:tmme} that of distributions.

\textit{Autocatalytic cycle.}---We now combine nonlinearity and driving in a minimal chemical reaction network [Figs.~\ref{fig:koopman}(a,e)]. A molecule cycles through a resting form $X$, an active form $Y$ and a third form $Z$, driven by a chemical fuel, $X\overset{a}{\to}Y\overset{b}{\to}Z\overset{c}{\to}X$. The active form $Y$ additionally catalyses both inactive forms into itself: $X+Y\overset{d}{\to}2Y$ and $Z+Y\overset{d}{\to}2Y$.  With $\bp=(x,y,z)$ the fractions of molecules in each form, mass action gives
\begin{equation}
    \dot{\bp}=\mathsf{K}\bp-d\, y\, \bp,
    \quad
    \mathsf{K}=\begin{pmatrix}
        -a & 0 & c \\
        a & d-b & 0 \\
        0 & b & -c
    \end{pmatrix},
    \label{eq:autocatalytic_spiral_dynamics}
\end{equation}
where the term $-d\,y\,\bp$, with $d\,y=\mathbf{1}\cdot \mathsf{K}\bp$, conserves probability; $\mathbf{1}$ is the all-ones vector. Equation~\eqref{eq:autocatalytic_spiral_dynamics} describes a single molecule with a population-dependent activation rate \(a+dy\), where \(y\) is the fraction of molecules in the active state. It becomes linear in projective coordinates, so that its Koopman eigenfunctions follow exactly~\cite{SM}. With the deviation $\bu=\bp-\bpi$, we find
\begin{equation}
    s_j(\bp)=\frac{\bvt_j\cdot\bu}{1+\bm{\kappa}\cdot\bu},
    \quad
    s_j\big(\varphi_t(\bp)\big)=e^{\lambda_jt}s_j(\bp),
    \label{eq:spiral_koopman}
\end{equation}
with $\bm{\kappa}$ the left eigenvector of $\mathsf{K}$, normalised such that $\bm{\kappa}\cdot\bpi=1$. The denominator is the memory of the catalyst, since $1+\bm{\kappa}\cdot\bu=\exp(d\int_0^\infty u_y\,\mathrm{d}t)>0$ is the excess of catalyst accumulated during the relaxation. A preparation rich in \(Y\) bypasses the initial activation lag and advances further along the nonlinear relaxation clock than its linearised amplitude would suggest. Conversely, a preparation poor in \(Y\) must first wait for spontaneous activation and therefore lags behind. The amplitude ratio of Eq.~\eqref{eq:criterion_2} follows exactly,
\begin{equation}
    q_\infty=\frac{|s_1(\bp_h)|}{|s_1(\bp_w)|}
    =q_0\,\frac{1+\bm{\kappa}\cdot\bu_w}{1+\bm{\kappa}\cdot\bu_h},
    \quad
    q_0=\frac{|\bvt_1\cdot\bu_h|}{|\bvt_1\cdot\bu_w|},
    \label{eq:spiral_qinf_general}
\end{equation}
i.e., autocatalysis multiplies the linear value $q_0$ by the ratio of accumulated catalyst.

\begin{figure}[htp]
    \centering
    \includegraphics[width=\linewidth]{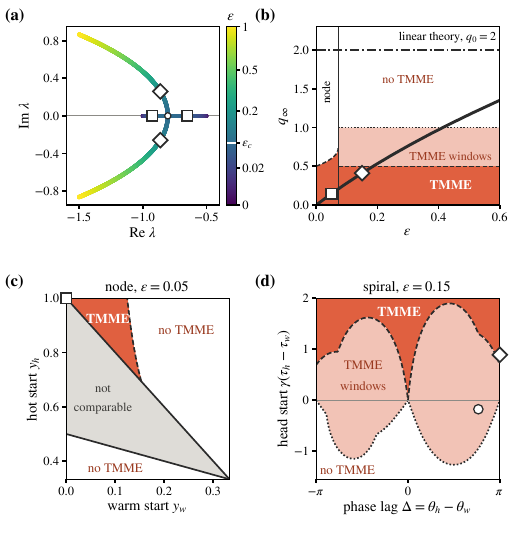}
    \caption{TMME in the autocatalytic cycle. {\bf(a)}~Slow eigenvalues of Eq.~\eqref{eq:spiral_lambda} as $\varepsilon$ increases (colour): two real eigenvalues meet at $\varepsilon=\varepsilon_c$ (open circle) and become a complex pair. {\bf(b)}~Exact amplitude ratio $q_\infty$ for pairs with $\Delta=\pi$: permanent TMME for \(q_\infty<\rho(\pi)\), recurrent windows for \(\rho(\pi)<q_\infty<\bar\rho(\pi)=1\), and no TMME for \(q_\infty>\bar\rho(\pi)\); solid: $q_\infty(\varepsilon)$ of the example pair; dash-dotted: linear theory prediction with $q_0 = 2$. {\bf(c)}~Node, $\varepsilon=0.05$ for all pairs on the line $\bp(y)=((1-y)/2,y,(1-y)/2)$; grey: not comparable; dashed: Eq.~\eqref{eq:criterion}. {\bf(d)}~Spiral, $\varepsilon = 0.15$. Dashed: $\ln[1/{\rho}(\Delta)]$, dotted: $\ln[1/\bar{\rho}(\Delta)]$. Squares and diamonds: the example pair; circle: the window pair.}
    \label{fig:tmme_maps}
\end{figure}

We set \(b=1\) to fix the unit of time and parametrise the remaining rates as $a=\varepsilon$, and
\begin{equation}
    c=\frac{1+\varepsilon}{2},
    \quad
    d=\frac{3}{2}(1-\varepsilon),
    \quad 0<\varepsilon\le1,
    \label{eq:spiral_rates}
\end{equation}
such that the steady state is uniform, $\bpi=(1,1,1)/3$, for all $\varepsilon$. Small $\varepsilon$ means slow spontaneous activation and strong autocatalysis. The two eigenvalues of $\mathsf{J}$ on the simplex are
\begin{equation}
        \lambda_{1,2} = -\frac{3}{4}(1+\varepsilon) \pm \frac{1}{4}\sqrt{1-14\varepsilon+\varepsilon^{2}},
    \label{eq:spiral_lambda}
\end{equation}
with $\gamma = -\operatorname{Re}\lambda_1$ and $\omega = \operatorname{Im}\lambda_1$, so that $\bm\pi$ is a stable node below $\varepsilon_c = (2-\sqrt{3})^2 \simeq 0.072$ and a stable spiral above it
[Fig.~\ref{fig:tmme_maps}(a)].

Consider a catalyst-rich hot preparation, $\bp_h=(0,1,0)$, and a catalyst-free warm one, $\bp_w=(1/2,0,1/2)$, so that $\bp_w\pprec\bp_h$. Both lie on the same line through $\bpi$, on opposite sides [Fig.~\ref{fig:koopman}(b,f)], with $\bu_w=-\frac12\bu_h$, so that $\Delta=\pi$ and $q_0=2$. Since $q_0$ exceeds $\bar\rho(\pi)\le1$~\cite{SM}, linear theory predicts that the hot preparation can never become closer to the steady state, for any $\varepsilon$ [dash-dotted line in Fig.~\ref{fig:tmme_maps}(b)]. Our general theory changes this picture. The $Y$-rich hot preparation runs ahead on the clock, while the $Y$-free warm one lags behind, and Eq.~\eqref{eq:spiral_qinf_general} gives $q_\infty=\varepsilon(3+\varepsilon)/(1+\varepsilon)$, which vanishes for strong autocatalysis~\cite{SM}. Hence, the TMME is permanent for strong autocatalysis, around node and spiral alike, recurrent at intermediate $\varepsilon$, and absent when spontaneous activation dominates [Fig.~\ref{fig:tmme_maps}(b)]. In the permanent regime, the hot preparation overtakes the warm one after a finite time and remains closer to the steady state in every monotone thereafter [Figs.~\ref{fig:koopman}(e--h), diamond in Fig.~\ref{fig:tmme_maps}(d)].

Other choices of initial preparations instead give recurrent windows. When the warm preparation consists mostly of the resting form $X$, its phase lag differs from $\pi$, and the hot preparation, although behind on the clock, is closer in every monotone during windows that recur twice per period [circle in Fig.~\ref{fig:tmme_maps}(d)].

Physically, a system rich in activated molecules returns to steady state faster, by every measure, than a mildly perturbed system lacking the activated molecular form, because the former carries its own catalyst.

\textit{Conclusions and outlook.}---We have derived an exact criterion (Theorem~\ref{thm:tmme}) for the TMME in nonlinear dynamics, showing that its late-time behaviour is governed by two distinct ingredients: a preparation-dependent Koopman clock and phase, and a geometric cost fixed by the steady state and the orientation of its slowest relaxation mode. The nonlinear clock captures finite-amplitude effects that are invisible to linearisation, while the rotating phase around driven spiral steady states produces recurrent Mpemba windows. The resulting framework unifies the Mpemba effect in linear and nonlinear systems, at equilibrium and in nonequilibrium steady states. In chemical reaction networks, as our autocatalytic model shows, the head start on the clock can come from the memory of an active catalyst.

Several extensions remain open. Here, we have restricted our analysis to classical systems. In quantum systems, where coherences play a central role in the Mpemba effect~\cite{carollo2021exponentially,Moroder2024,chatterjee2023multiple,zhang2025observation,Summer2026,ares2025quantum}, a direct application of our criterion to populations alone is generally insufficient. Extending the framework to account for quantum coherences~\cite{buscemi2017quantum,alberti1980problem,lindblad1976generators,gorini1976completely} is therefore a natural next step. Likewise, for systems relaxing towards limit cycles rather than fixed points~\cite{li2026synchronization}, we anticipate that the framework can be generalised through a Floquet--Koopman description~\cite{wilson2016isostable}.

\textit{Acknowledgments.}---TVV was supported by JSPS KAKENHI Grants No.~JP23K13032, No.~JP26K00019, No.~JP26K00022, and No.~JP26H02015. CEF acknowledge financial support from the Brazilian agencies CNPq (Grant No. 146224/2021-3) and FAPESP (Grants No. 2022/15453-0 and No. 2024/03763-0). CEF conducted part of this research while visiting the Yukawa Institute for Theoretical Physics (YITP), Kyoto University; JB conducted part of this research while visiting the Universidade de São Paulo, with financial support from FAPESP  (Grant No. 2022/15453-0).

\textit{Data availability.}---The data and software that support the findings of this article are available from the authors upon reasonable request.

\bibliography{refs}
\end{document}


\title{Supplemental Material for ``Nonlinear Relaxation Clocks and the Mpemba Effect''}
\author{Jonas Berx}
\affiliation{Niels Bohr Institute, University of Copenhagen, Blegdamsvej 17, 2100 Copenhagen, Denmark}
\author{Tan Van Vu}
\affiliation{Center for Gravitational Physics and Quantum Information, Yukawa Institute for Theoretical Physics, Kyoto University, Kitashirakawa Oiwakecho, Sakyo-ku, Kyoto 606-8502, Japan}
\author{Carlos E. Fiore}
\affiliation{Universidade de S\~ao Paulo, Instituto de F\'isica, Rua do Mat\~ao, 1371, 05508-090 S\~ao Paulo, SP, Brazil}
\maketitle

\section{Koopman eigenfunctions and late-time asymptotics}\label{sec:koopman}

Let $\dot{\bp}=\bG(\bp)$ be a nonlinear master equation on $n\ge2$ states with flow map $\varphi_t$, steady state $\bpi$, where $\bG(\bpi)=0$ and $\pi_k>0$ for all $k$, and basin of attraction $\mathcal{B}(\bpi)$. The Jacobian $\mathsf{J}=\mathrm{D}\bG(\bpi)$, restricted to deviations $\bu$ with $\sum_ku_k=0$, has eigenvalues $\lambda_1,\dots,\lambda_{n-1}$ with right (left) eigenvectors $\bv_j$ ($\bvt_j$), normalised as $\bvt_j\cdot\bv_k=\delta_{jk}$. We consider two cases:
\begin{enumerate}
\item[(a)] Stable node: $\lambda_1=-\gamma<0$ is real and simple, and $\mathrm{Re}\,\lambda_j<-\gamma$ for $j\ge2$;  the right eigenvector $\bv_1$ is real.
\item[(b)] Stable spiral: $\lambda_1=-\gamma+i\omega$ and $\lambda_2=\bar\lambda_1$, with $\gamma,\omega>0$, and $\mathrm{Re}\,\lambda_j<-\gamma$ for $j\ge3$; $\bm v_2 = \bar{\bm v}_1$, so that $\bvt_1\cdot\bar{\bv}_1=0$.
\end{enumerate}
The Koopman operator $U^t$ acts on observables as $(U^tf)(\bp)=f(\varphi_t(\bp))$. Its eigenfunctions obey
\begin{equation}
    s_j\big(\varphi_t(\bp)\big)=e^{\lambda_jt}\,s_j(\bp).
    \label{eq:eigenfunction}
\end{equation}%
Near $\bpi$ they reduce to $s_j(\bp)\simeq\bvt_j\cdot(\bp-\bpi)$, and they extend to the whole basin $\mathcal{B}(\bpi)$ as the nonlinear continuations of these linear coordinates~\cite{MAUROY201319}. Expanding the identity observable in eigenfunctions and their products gives the Koopman mode expansion
\begin{equation}
    \varphi_t(\bp)-\bpi=\sum_js_j(\bp)\,e^{\lambda_jt}\bv_j+\sum_{|\bm{m}|\ge2}\left[\prod_js_j(\bp)^{m_j}\right]e^{(\bm{m}\cdot\bm{\lambda})t}\bv_{\bm{m}},
    \label{eq:kme}
\end{equation}
where the second sum, with multi-indices $\bm{m}$ of nonnegative integers, collects the higher-order corrections. We assume that the expansion converges in a neighbourhood of $\bpi$, as it does for analytic $\bG$ with a nonresonant spectrum~\cite{MAUROY201319}. Since $s_j(\varphi_{t_0}(\bp))=e^{\lambda_jt_0}s_j(\bp)$, Eq.~\eqref{eq:kme} then holds for every $\bp\in\mathcal{B}(\bpi)$ at all times after the trajectory has entered this neighbourhood, which is all we need below.

\begin{lemma}[Late-time deviation]\label{lem:asym}
For every $\bp\in\mathcal{B}(\bpi)$,
\begin{equation}
    e^{\gamma t}\Big(\varphi_t(\bp)-\bpi-\mathrm{Re}\big[n_1\,s_1(\bp)\,e^{i\omega t}\,\bv_1\big]\Big)\xrightarrow[t\to\infty]{}0,
    \label{eq:asym}
\end{equation}%
with $n_1=1$ for a node, where $s_1$ and $\bv_1$ are real and $\omega=0$, and $n_1=2$ for a spiral.
\end{lemma}
\begin{proof}[Proof]
Every term in Eq.~\eqref{eq:kme} except the slowest one, or slowest pair, decays strictly faster than $e^{-\gamma t}$, since $\mathrm{Re}\,\lambda_j<-\gamma$ for the remaining linear terms and $\mathrm{Re}(\bm{m}\cdot\bm{\lambda})\le-2\gamma$ for $|\bm{m}|\ge2$. For a spiral, the terms of $\lambda_1$ and $\bar\lambda_1$ combine into $2\,\mathrm{Re}[s_1(\bp)e^{\lambda_1t}\bv_1]$, which gives $n_1=2$.
\end{proof}

For a spiral, $e^{\gamma t}(\varphi_t(\bp)-\bpi)$ itself keeps rotating, so that only the difference in Eq.~\eqref{eq:asym} converges. This is the only place where the nonlinear dynamics enters. For a linear master equation, Eq.~\eqref{eq:asym} holds with $s_1(\bp)=\bvt_1\cdot(\bp-\bpi)$, which is exactly the coefficient $a_2$ of Ref.~\cite{van2025thermomajorization}. Writing $n_1s_1(\bp)=e^{-\gamma\tau(\bp)+i\theta(\bp)}$, Eq.~\eqref{eq:asym} becomes
\begin{equation}
    \varphi_t(\bp)-\bpi\simeq e^{-\gamma(t+\tau)}\,\bR(\omega t+\theta),\qquad\bR(\phi)=\mathrm{Re}\big[\bv_1e^{i\phi}\big],
    \label{eq:latedev}
\end{equation}%
where $\simeq$ means that the difference vanishes faster than $e^{-\gamma t}$. By Eq.~\eqref{eq:eigenfunction}, the isostable time and the phase evolve as $\tau(\varphi_t(\bp))=\tau(\bp)+t$ and $\theta(\varphi_t(\bp))=\theta(\bp)+\omega t$. For a node $\theta\in\{0,\pi\}$, i.e., $e^{i\theta}=\sigma=\sign s_1$, so that $\bR(\theta)=\sigma\bv_1$ and the state approaches $\bpi$ along $\pm\bv_1$. For a spiral the state approaches $\bpi$ along a logarithmic spiral, and the strong stable manifold $s_1=0$ reduces to $\bpi$ itself. In both cases, at late times every preparation is characterised by two numbers only: the clock $\tau$, which sets the magnitude of the deviation, and the phase $\theta$, which sets its direction. We denote by $\Phi$ the set of phases that occur: $\Phi=\{0,\pi\}$ for a node and $\Phi=[0,2\pi)$ for a spiral. On $\Phi$, $\bR(\phi)\neq0$: for a node $\bR(0)=-\bR(\pi)=\bv_1$, and for a spiral $\mathrm{Re}\,\bv_1$ and $\mathrm{Im}\,\bv_1$ are linearly independent because $\bv_1$ and $\bar\bv_1$ are.

\section{Proof of Theorem 1 of the main text}\label{sec:proof}

The idea is to rescale both Lorenz height curves by $e^{\gamma t}$, so that at late times each one approaches a fixed late shape weighted by $e^{-\gamma\tau}$; the TMME then reduces to comparing these two weighted shapes on a finite set of points, which is exactly the condition $\gamma(\tau_h-\tau_w)>\ln[1/\rho(\Delta)]$. After recalling the definitions and restating Theorem~1, we collect the properties of Lorenz heights that we need (Lemma~\ref{lem:lorenz}), use them to characterise the late shapes and the threshold $\rho$ (Lemma~\ref{lem:shapes}), derive the late-time asymptotics of the Lorenz heights (Lemma~\ref{lem:latelorenz}), prove sufficiency and necessity, and finally treat the recurrent windows of a spiral (Proposition~\ref{prop:windows}).

\subsection{Definitions and statement}\label{sec:statement}
We recall the definitions of the main text. The Lorenz height of $\bp$ relative to $\bpi$ is
\begin{equation}
    \ell_x(\bp)=\max_{\bc}\big\{\bc\cdot(\bp-\bpi):\,0\le c_k\le 1,\ \bc\cdot\bpi=x\big\},\qquad x\in[0,1].
    \label{eq:lorenz}
\end{equation}%
We write $\bp'\pprec\bp$ if $\ell_x(\bp')\le\ell_x(\bp)$ for all $x\in[0,1]$, and call the order strict if $\ell_x(\bp')<\ell_x(\bp)$ for all $x\in(0,1)$.

\begin{definition}[TMME]\label{def:tmme}
Two preparations $\bp_h,\bp_w\in\mathcal{B}(\bpi)$ with $\bp_w\pprec\bp_h$ show a thermomajorization Mpemba effect (TMME) if there is a finite time $t^*$ such that $\bp_h(t)\pprec\bp_w(t)$ strictly for all $t>t^*$.
\end{definition}

At late times, the Lorenz heights approach rescaled copies of the late shape $H$, proven in Lemma~\ref{lem:latelorenz} below,
\begin{equation}
    e^{\gamma t}\ell_x\big(\bp(t)\big)-e^{-\gamma\tau}H(x,\omega t+\theta)\to0,\qquad H(x,\phi)=\ell_x\big(\bpi+\bR(\phi)\big),
    \label{eq:late}
\end{equation}%
with $\bR(\phi)$ from Eq.~\eqref{eq:latedev}. Two preparations with phase lag $\Delta=\theta_h-\theta_w$ are compared through the thresholds
\begin{equation}
    \rho(\Delta)=\min_{\phi\in\Phi}\,\min_{x\in(0,1)}\,\frac{H(x,\phi)}{H(x,\phi+\Delta)}\in(0,1], \qquad
\bar\rho(\Delta) = \max_{\phi\in\Phi}\,\min_{x\in(0,1)} \frac{H(x,\phi)}{H(x,\phi+\Delta)},
    \label{eq:rho}
\end{equation}%
Lemma~\ref{lem:shapes} below shows that $\rho(\Delta)\in(0,1]$. In terms of these quantities, the main result of the Letter reads as follows.

\begin{theoremone}
Let $\bpi$ be a stable node or a stable spiral, and let $\bp_h,\bp_w\in\mathcal{B}(\bpi)$ with $\bp_w\pprec\bp_h$ at $t=0$ and $s_1(\bp_h),s_1(\bp_w)\neq0$. If
\begin{equation}
    \gamma\,(\tau_h-\tau_w)>\ln\frac{1}{\rho(\Delta)},
    \label{eq:criterion}
\end{equation}%
the TMME occurs; if the reverse strict inequality holds, it does not.
\end{theoremone}

Since $n_1|s_1|=e^{-\gamma\tau}$, with the same $n_1$ for both preparations, Eq.~\eqref{eq:criterion} is equivalent to
\begin{equation}
    q_\infty\equiv\frac{|s_1(\bp_h)|}{|s_1(\bp_w)|}=e^{-\gamma(\tau_h-\tau_w)}<\rho(\Delta),\qquad\Delta\equiv\arg\frac{s_1(\bp_h)}{s_1(\bp_w)}.
    \label{eq:qinf}
\end{equation}%

\subsection{Properties of Lorenz heights}\label{sec:lorenzprop}
Since $\ell_x(\bp)$ in Eq.~\eqref{eq:lorenz} depends only on the deviation $\bu=\bp-\bpi$, we use it for any vector $\bpi+\bu$ with $\sum_ku_k=0$, not necessarily nonnegative.

\begin{lemma}[Lorenz heights]\label{lem:lorenz}
For deviations $\bu$ and $\bu'$ with $\sum_ku_k=\sum_ku'_k=0$:
\begin{enumerate}
\item[(i)] Homogeneity: $\ell_x(\bpi+a\bu)=a\,\ell_x(\bpi+\bu)$ for $a\ge0$.
\item[(ii)] Continuity: $|\ell_x(\bpi+\bu)-\ell_x(\bpi+\bu')|\le\sum_k|u_k-u_k'|$, uniformly in $x$.
\item[(iii)] Mirror symmetry: $\ell_x(\bpi-\bu)=\ell_{1-x}(\bpi+\bu)$.
\item[(iv)] Endpoints and positivity: $\ell_0=\ell_1=0$, and for $\bu\neq0$, $\ell_x(\bpi+\bu)>0$ on $(0,1)$.
\item[(v)] Piecewise linearity: $\ell_x$ is piecewise linear and concave in $x$, with kinks in the finite set $X=\{\sum_{k\in S}\pi_k:\emptyset\neq S\subsetneq\{1,\dots,n\}\}\subset(0,1)$, which depends only on $\bpi$.
\end{enumerate}
Consequently, two Lorenz heights are ordered for all $x\in[0,1]$ iff they are ordered on $X$, and strictly ordered on $(0,1)$ iff they are strictly ordered on $X$.
\end{lemma}
\begin{proof}[Proof]
(i) holds since a maximum of linear functions scales linearly, and (ii) since $0\le c_k\le1$. (iii) follows by replacing $\bc$ by $\bm{1}-\bc$ in Eq.~\eqref{eq:lorenz} and using $\sum_ku_k=0$. (v): the maximiser fills states in order of decreasing $u_k/\pi_k$, so $\ell_x$ is piecewise linear in $x$, with slopes $u_k/\pi_k$ on segments of length $\pi_k$; its kinks therefore lie in $X$, and since the slopes decrease, $\ell_x$ is concave. (iv): only $\bc=0$ ($\bc=\bm{1}$) is allowed at $x=0$ ($x=1$), so that $\ell_0=\ell_1=0$. For $\bu\neq0$ the initial slope $\max_ku_k/\pi_k$ is positive, because $\sum_ku_k=0$, and a concave function that vanishes at $x=0$ and $x=1$ and increases at $x=0$ is positive in between. Finally, by (iv) and (v), the difference of two Lorenz heights is linear between consecutive points of $X\cup\{0,1\}$ and vanishes at $x=0,1$, which proves the last statement.
\end{proof}

\subsection{Late shapes and threshold}\label{sec:shapes}
\begin{lemmanew}[Late shapes]\label{lem:shapes}
The late shape $H(x,\phi)$ of Eq.~\eqref{eq:late} is continuous in $\phi$, uniformly in $x$, positive on $(0,1)$, piecewise linear in $x$ with kinks in $X$ for every $\phi$, and obeys $H(x,\phi+\pi)=H(1-x,\phi)$; on $X\times\Phi$ it is bounded from below by some $H_{\min}>0$. Moreover:
\begin{enumerate}
\item[(a)] the minimum over $x$ in Eq.~\eqref{eq:rho} is attained on $X$;
\item[(b)] $\rho(0) = 1$, $\rho(\Delta) \le 1$ for all $\Delta$, and $\bar\rho(\pi) \le 1$;
\item[(c)] for a node, with $G_+(x)=H(x,0)$ and $G_-(x)=H(x,\pi)=G_+(1-x)$, one has $\rho(\pi)=r\equiv\min_xG_+(x)/G_-(x)$, and the minimum in Eq.~\eqref{eq:rho} is attained at $\phi=\theta_w$ for either sign of $s_1^w$.
\end{enumerate}
\end{lemmanew}
\begin{proof}[Proof]
The late shape inherits the properties of Lemma~\ref{lem:lorenz}: by (ii) it is continuous in $\phi$, uniformly in $x$; by (iv) and $\bR(\phi)\neq0$ it is positive on $(0,1)$, and since $X\times\Phi$ is compact, $H\ge H_{\min}>0$ on $X\times\Phi$; by (v) its kinks lie in $X$ for every $\phi$; and since $\bR(\phi+\pi)=-\bR(\phi)$, (iii) gives $H(x,\phi+\pi)=H(1-x,\phi)$.

(a) On each interval between consecutive points of $X$ both shapes are linear and positive, so that their ratio is monotone, and on the first and last interval both vanish at the endpoint, so that their ratio is constant.

(b) Clearly $\rho(0)=1$. If $\rho(\Delta)>1$, then $H(x,\phi)>H(x,\phi+\Delta)$ for all $\phi\in\Phi$, and summing (for a node) or integrating (for a spiral) over $\Phi$ would give a strict inequality between two equal quantities. For $\Delta = \pi$, $H(x,\phi)/H(x,\phi+\pi) = H(x,\phi)/H(1-x,\phi)$ is the reciprocal of its value at $1-x$, so the minimum over $x$ is at most $1$ for every $\phi$, and $\bar\rho(\pi)\le1$.

(c) For a node, $\Delta\in\{0,\pi\}$, and the two phases in $\Phi$ give the same value,
\begin{equation}
    \min_x\frac{G_-(x)}{G_+(x)}=\min_x\frac{G_+(1-x)}{G_-(1-x)}=\min_x\frac{G_+(x)}{G_-(x)}=r,
    \label{eq:r}
\end{equation}
so that $\rho(\pi)=r$ and the minimum in Eq.~\eqref{eq:rho} is attained at $\phi=\theta_w$ for either sign of $s_1^w$.
\end{proof}

\subsection{Late-time Lorenz heights}\label{sec:latelorenz}
\begin{lemma}[Late-time Lorenz heights]\label{lem:latelorenz}
For every $\bp\in\mathcal{B}(\bpi)$, with clock $\tau$ and phase $\theta$,
\begin{equation}
    e^{\gamma t}\ell_x\big(\bp(t)\big)=e^{-\gamma\tau}H(x,\omega t+\theta)+o(1),
    \label{eq:latelorenz}
\end{equation}%
where $o(1)$ vanishes uniformly in $x$ as $t\to\infty$. This is Eq.~\eqref{eq:late}. For a node it reduces to $\ell_x(\bp(t))\simeq e^{-\gamma(t+\tau)}G_\sigma(x)$.
\end{lemma}
\begin{proof}[{Proof}]
{By (i) of Lemma~\ref{lem:lorenz}, $e^{\gamma t}\ell_x(\bp(t))=\ell_x\big(\bpi+e^{\gamma t}(\bp(t)-\bpi)\big)$.} {By Lemma~\ref{lem:asym}, $e^{\gamma t}(\bp(t)-\bpi)=e^{-\gamma\tau}\bR(\omega t+\theta)+o(1)$, so that (ii) and (i) once more give Eq.~\eqref{eq:latelorenz}, uniformly in $x$.}
\end{proof}

\subsection{Proof of the theorem}\label{sec:proofproper}
\begin{proof}[{Proof of Theorem~1}]
Let $\phi_t=\omega t+\theta_w\in\Phi$, so that $\omega t+\theta_h=\phi_t+\Delta$, and define the rescaled difference
\begin{equation}
    D_x(t)\equiv e^{\gamma t}\big[\ell_x(\bp_w(t))-\ell_x(\bp_h(t))\big].
    \label{eq:D}
\end{equation}
{By Lemma~\ref{lem:latelorenz},}
\begin{equation}
    D_x(t)=e^{-\gamma\tau_w}H(x,\phi_t)-e^{-\gamma\tau_h}H(x,\phi_t+\Delta)+o(1).
    \label{eq:D2}
\end{equation}
For a node $\phi_t=\theta_w$ is constant and $D_x(t)$ converges; for a spiral $\phi_t$ winds around the circle and $D_x(t)$ has no limit. The proof treats both cases at once, because it only uses bounds that hold for every $\phi\in\Phi$.

\textit{Sufficiency.}---By the definition of $\rho$, $H(x,\phi)\ge\rho(\Delta)H(x,\phi+\Delta)$ for all $x\in X$ and $\phi\in\Phi$. Hence the leading part of Eq.~\eqref{eq:D2} obeys
\begin{equation}
    e^{-\gamma\tau_w}H(x,\phi)-e^{-\gamma\tau_h}H(x,\phi+\Delta)\ge H(x,\phi+\Delta)\big[\rho(\Delta)e^{-\gamma\tau_w}-e^{-\gamma\tau_h}\big]\ge H_{\min}\big[\rho(\Delta)e^{-\gamma\tau_w}-e^{-\gamma\tau_h}\big]\equiv2\epsilon,
\end{equation}
and $\epsilon>0$ is equivalent to Eq.~\eqref{eq:criterion}. Since $X$ is finite, there is a finite $t^*$ such that the $o(1)$ term in Eq.~\eqref{eq:D2} is smaller than $\epsilon$ at all points of $X$ for $t>t^*$. {Then $D_x(t)>\epsilon>0$ on $X$, and by Lemma~\ref{lem:lorenz}, $\ell_x(\bp_h(t))<\ell_x(\bp_w(t))$ for all $x\in(0,1)$: $\bp_h(t)\pprec\bp_w(t)$ strictly, i.e., the TMME occurs.}

{\textit{Necessity.}---Suppose $\gamma(\tau_h-\tau_w)<\ln[1/\rho(\Delta)]$, and let $(x^*,\phi^*)$ attain the minimum in Eq.~\eqref{eq:rho}, with $x^*\in X$; for a node, choose $\phi^*=\theta_w$ (Lemma~\ref{lem:shapes}).} Then
\begin{equation}
    e^{-\gamma\tau_w}H(x^*,\phi^*)-e^{-\gamma\tau_h}H(x^*,\phi^*+\Delta)=H(x^*,\phi^*+\Delta)\big[\rho(\Delta)e^{-\gamma\tau_w}-e^{-\gamma\tau_h}\big]<0,
\end{equation}
and by continuity in $\phi$ this remains negative, bounded away from zero, on an interval $I\ni\phi^*$. For a node $\phi_t=\phi^*$ at all times; for a spiral $\phi_t$ enters $I$ once every half period $\pi/\omega$. Hence $D_{x^*}(t)<0$ at arbitrarily late times, so the monotone at $x^*$ ranks $\bp_h$ as farther than $\bp_w$ at arbitrarily late times, and no TMME occurs. For a node the order at $x^*$ is never reversed; for a spiral it may reverse during part of each period, but not permanently.
\end{proof}

{For a node, the theorem takes a particularly simple form.}
\begin{corollary}[Node]\label{cor:node}
{For a stable node, with $\sigma=\sign s_1$, Eq.~\eqref{eq:criterion} becomes}
\begin{equation}
    \gamma(\tau_h-\tau_w)>\frac{1-\sigma_h\sigma_w}{2}\ln\frac1r.
    \label{eq:node}
\end{equation}%
\end{corollary}
\begin{proof}[{Proof}]
{For $\sigma_h=\sigma_w$, $\Delta=0$ and $\rho(0)=1$; for $\sigma_h=-\sigma_w$, $\Delta=\pi$ and $\rho(\pi)=r$, by Lemma~\ref{lem:shapes}.}
\end{proof}

\subsection{Recurrent windows}\label{sec:windows}
{For a spiral, the late-time order at time $t$ depends on the phase $\phi_t$, through}
{\begin{equation}
    \mu(\phi)=\gamma(\tau_h-\tau_w)+\min_x\ln\frac{H(x,\phi)}{H(x,\phi+\Delta)}.
    \label{eq:mu}
\end{equation}}%
Its minimum and maximum over $\phi$ are $\gamma(\tau_h-\tau_w)-\ln[1/\rho(\Delta)]$ and $\gamma(\tau_h-\tau_w)-\ln[1/\bar\rho(\Delta)]$, respectively, with $\rho(\Delta),\,\bar\rho(\Delta)$ given by Eq.~\eqref{eq:rho}. By Lemma~\ref{lem:shapes}, $H(x,\phi+\pi) = H(1-x,\phi)$, so relabelling $x \to 1-x$ in Eq.~\eqref{eq:mu} gives
$\mu(\phi+\pi) = \mu(\phi)$: the late-time order is $\pi$-periodic in the phase, and the
minimisation (maximisation) over $\phi$ in Eq.~\eqref{eq:rho} may be restricted to $[0,\pi)$.

\begin{proposition}[Recurrent windows]\label{prop:windows}
{Let $\bpi$ be a stable spiral.} {For every $\delta>0$ there is a time $t_\delta$ such that, for all $t>t_\delta$, $\bp_h(t)\pprec\bp_w(t)$ strictly whenever $\mu(\phi_t)>\delta$, whereas the Lorenz height at some $x\in X$ ranks $\bp_h(t)$ as farther than $\bp_w(t)$ whenever $\mu(\phi_t)<-\delta$.} In particular, if $\ln[1/\bar\rho(\Delta)] < \gamma(\tau_h-\tau_w) < \ln[1/\rho(\Delta)]$, the order reverses during a window in every half period $\pi/\omega$, and reverts during another window, indefinitely.
\end{proposition}
\begin{proof}[{Proof}]
{The leading part of Eq.~\eqref{eq:D2} equals $e^{-\gamma\tau_h}H(x,\phi_t+\Delta)\big[e^{\gamma(\tau_h-\tau_w)}H(x,\phi_t)/H(x,\phi_t+\Delta)-1\big]$.} {If $\mu(\phi_t)>\delta$, the square bracket exceeds $e^{\delta}-1$ for all $x\in X$, so that the leading part exceeds $e^{-\gamma\tau_h}H_{\min}(e^{\delta}-1)$ on $X$.} {If $\mu(\phi_t)<-\delta$, the square bracket is smaller than $e^{-\delta}-1$ at the minimising $x\in X$ (Lemma~\ref{lem:shapes}), so that the leading part is smaller than $-e^{-\gamma\tau_h}H_{\min}(1-e^{-\delta})$ there.} {Choosing $t_\delta$ such that the $o(1)$ term in Eq.~\eqref{eq:D2} is smaller than $e^{-\gamma\tau_h}H_{\min}(1-e^{-\delta})$ on $X$ for all $t>t_\delta$, and using Lemma~\ref{lem:lorenz}, proves the first statement.} For the second, $\mu$ is continuous and takes both signs, so that for small enough $\delta$ the sets $\{\mu>\delta\}$ and $\{\mu<-\delta\}$ contain open intervals of phases, which $\phi_t=\omega t+\theta_w$ enters once every half period, since $\mu(\phi+\pi) = \mu(\phi)$.
\end{proof}

\section{Consequences and limiting cases}\label{sec:consequences}

\subsection{Single-measure distances are insensitive to the sign of $s_1$ and windows are wider}\label{sec:signblind}
Let $D_f(\bp\|\bpi)=\sum_k\pi_kf(p_k/\pi_k)$ be an $f$-divergence with $f$ twice differentiable at $1$, $f(1)=0$, and $f''(1)>0$. Expanding around $\bpi$,
\begin{equation}
    D_f(\bpi+\bu\|\bpi)=\frac{f''(1)}{2}\sum_k\frac{u_k^2}{\pi_k}+O(|\bu|^3),
\end{equation}
which is even in $\bu$ at leading order. With Eq.~\eqref{eq:kme}, $D_f(\bp(t)\|\bpi)\simeq\frac12f''(1)e^{-2\gamma(t+\tau)}\chi^2(\bR(\omega t+\theta))$, with $\chi^2(\bR)=\sum_kR_k^2/\pi_k$ and $\chi^2(-\bR)=\chi^2(\bR)$. For a node, $\bR(\theta)=\sigma\bv_1$, so the late-time order in $D_f$ is decided by $\tau$ alone: the hot preparation is eventually closer iff $\tau_h>\tau_w$, whatever $\sigma_h\sigma_w$. The total variation, $\frac12\sum_k|u_k|$, is even in $\bu$ exactly and gives the same conclusion. {For preparations on opposite sides of $s_1=0$ with $0<\gamma(\tau_h-\tau_w)<\ln(1/r)$, these distances therefore report a Mpemba effect, while by Theorem~1 some monotone, namely the Lorenz height at the minimiser $x^*$ of Eq.~\eqref{eq:r}, ranks the hot preparation as farther at all late times.} This is the late-time content of the observation that single distances and thermomajorization can disagree~\cite{van2025thermomajorization}.

For the windows, let $M$ be any monotone that is homogeneous of degree $k>0$ in $\bu$ at late times, such as the total variation ($k=1$) or an $f$-divergence ($k=2$), and let $m(\phi)=M(\bpi+\bR(\phi))$. For a spiral, $M(\bp_h(t))<M(\bp_w(t))$ at late times iff $q^k<m(\phi_t)/m(\phi_t+\Delta)$ with $q=e^{-\gamma(\tau_h-\tau_w)}$. Whenever $\bp_h(t)\pprec\bp_w(t)$, every monotone ranks $\bp_h$ as closer; hence the set of phases at which the order holds in every monotone is contained in the set of phases at which it holds in $M$. Repeated crossings of a single distance~\cite{biswas2025active,chatterjee2023multiple} therefore occur in windows that contain the measure-independent windows, and can exist when the latter do not.

\subsection{Linearised criteria}\label{sec:linearized}
Expanding the Koopman eigenfunction around $\bpi$,
\begin{equation}
    s_1(\bpi+\bu)=\bvt_1\cdot\bu+\tfrac12\bu\cdot\mathsf{Q}\,\bu+O(|\bu|^3),
\end{equation}
with a symmetric tensor $\mathsf{Q}$ fixed by the second derivatives of $\bG$ at $\bpi$~\cite{MAUROY201319}. {Criteria based on the linearisation, including Ornstein--Uhlenbeck (i.e., quadratic) approximations~\cite{yaacoby2026rule}, replace $s_1$ by its first term, i.e., the clock by $\tau_{\mathrm{lin}}=-\gamma^{-1}\ln|\bvt_1\cdot\bu|$.} The relative error is of order $|\bu|$, the distance of the preparation from $\bpi$, which is not small for Mpemba preparations. In the autocatalytic cycle of the main text the correction is a multiplicative factor, $1/(1+\bm{\kappa}\cdot\bu)$, which for the example pair changes the amplitude ratio from $q_0=2$ to $q_\infty=\varepsilon(3+\varepsilon)/(1+\varepsilon)$.

\subsection{Symmetry-protected strong effects}\label{sec:symmetry}
\begin{lemma}
Let $S$ be a permutation of the states with $\varphi_t\circ S=S\circ\varphi_t$ (equivariant dynamics) and $S\bpi=\bpi$, let $\lambda_1$ be simple, and let the slow mode be odd, $S\bv_1=-\bv_1$. Then $s_1\circ S=-s_1$ on $\mathcal{B}(\bpi)$, and $s_1=0$ on the fixed set $\{\bp:S\bp=\bp\}$.
\end{lemma}
\begin{proof}
By equivariance, $s_1(S\varphi_t(\bp))=s_1(\varphi_t(S\bp))=e^{\lambda_1t}s_1(S\bp)$, so $s_1\circ S$ is a Koopman eigenfunction with eigenvalue $\lambda_1$. Its linear part is $(S^{\intercal}\bvt_1)\cdot\bu=-\bvt_1\cdot\bu$, because $S$ is orthogonal and $S\bv_1=-\bv_1$ implies $S^{\intercal}\bvt_1=-\bvt_1$. Since $\lambda_1$ is the slowest eigenvalue, it is nonresonant [$\lambda_1\neq\bm{m}\cdot\bm{\lambda}$ for $|\bm{m}|\ge2$, as $\mathrm{Re}(\bm{m}\cdot\bm{\lambda})\le-2\gamma$], and the eigenfunction with a given linear part is unique~\cite{MAUROY201319}. Hence $s_1\circ S=-s_1$, and on the fixed set $s_1=-s_1=0$.
\end{proof}
Every preparation on the fixed set therefore relaxes at the faster rate and shows a strong Mpemba effect with respect to every partner it starts farther from, exactly and not only to linear order. This covers the strong effects of symmetric spin models relaxing towards states that respect the symmetry~\cite{PhysRevX.9.021060,blom2026strong}. Around a spiral, $s_1=0$ imposes two real conditions, so that in the absence of such a symmetry the strong stable manifold reduces to $\bpi$.

\section{Practical procedure to computing the Mpemba effect}\label{sec:procedure}

For a given nonlinear master equation $\dot{\bp}=\bG(\bp)$, Theorem~1 can be applied using the following ``recipe''. Steps 1--3 involve the steady state only and are carried out just once; steps 4--6 are repeated for every pair of preparations for which one wants to determine whether the Mpemba effect occurs.
\begin{enumerate}
\item \emph{Steady state and slow spectrum.} First solve $\bG(\bpi)=0$, check that the steady state is physically allowed, $\pi_k>0$ for all $k$, and diagonalise the Jacobian $\mathsf{J}=\mathrm{D}\bG(\bpi)$ on the plane $\sum_ku_k=0$. Identify the slowest eigenvalue $\lambda_1=-\gamma+i\omega$, check that it is real and simple (node) or forms a simple complex pair with $\bar\lambda_1$ (spiral), and compute eigenvectors $\bv_1$ and $\bvt_1$ with $\bvt_1\cdot\bv_1=1$. If the dynamics has several attractors, check that both preparations lie in $\mathcal{B}(\bpi)$.
\item \emph{Late shapes.} For $\phi\in\Phi$, compute the Lorenz curve $H(x,\phi)$ of $\bR(\phi)=\mathrm{Re}[\bv_1e^{i\phi}]$: sorting the states by decreasing $R_k/\pi_k$, the cumulative sums of $\pi_k$ and $R_k$ give its kinks. The full set $X$ is not needed, since two Lorenz curves are ordered iff they are ordered at the union of their kinks, at most $2(n-1)$ points (Lemma~\ref{lem:lorenz}).
\item \emph{Threshold.} Evaluate $\rho(\Delta)$ and $\bar\rho(\Delta)$ from Eq.~\eqref{eq:rho} by minimising the ratio of the two shapes over their kinks, and, for a spiral, over a grid of phases $\phi$; for a node only $r$ is required.
\item \emph{Initial order.} Check first that $\bp_w\pprec\bp_h$ by comparing the Lorenz heights at the union of their kinks. If neither curve lies below the other, the hot preparation is not farther in every monotone, and the TMME is not defined. This means that one can always come up with a monotone in which the initial order reverses. 
\item \emph{Koopman amplitudes.} Compute $s_1(\bp_h)$ and $s_1(\bp_w)$, in closed form if the dynamics can be linearised exactly, and otherwise from a single trajectory by the Laplace average with the observable $f(\bp)=\bvt_1\cdot(\bp-\bpi)$, for which $\nabla f\cdot\bv_1=1$ and hence $f^*_{\lambda_1}=s_1$. Numerically, one integrates until $e^{-\lambda_1t}\,\bvt_1\cdot(\bp(t)-\bpi)$ has converged, and checks convergence by doubling the integration time. The linear amplitude $\bvt_1\cdot(\bp(0)-\bpi)$ must \emph{not} be used, since it fails precisely far from $\bpi$.
\item \emph{Decision.} Form $q_\infty$ and $\Delta$ from Eq.~\eqref{eq:qinf}. The TMME occurs if $q_\infty<\rho(\Delta)$ and does not if $q_\infty>\rho(\Delta)$; for a spiral, $q_\infty<\bar\rho(\Delta)$ in addition gives recurrent windows at the phases where $\mu(\phi)>0$, Eq.~\eqref{eq:mu}. If $s_1(\bp_h)=0\neq s_1(\bp_w)$, the hot preparation relaxes at a faster rate and the TMME always occurs (strong effect); if $s_1(\bp_w)=0\neq s_1(\bp_h)$, it never does. The marginal case $q_\infty=\rho(\Delta)$, and the case where both amplitudes vanish, require the next order.
\end{enumerate}
Theorem~1 guarantees a finite crossing time $t^*$ but does not give its value. The value follows from the trajectories, either exact as in Eq.~\eqref{eq:spiral_exact_trajectory} or numerical, as the last root of $\max_x[\ell_x(\bp_h(t))-\ell_x(\bp_w(t))]$. Direct simulation of the Lorenz heights at late times also provides an independent check of the decision.

\section{Laplace averaging}\label{sec:laplace}

To compute the Koopman eigenfunctions numerically for systems without a closed-form solution, it suffices to take any observable $f$ of the state $\bp$, follow it along the trajectory, weight it by $e^{-\lambda t}$, and average over time:
\begin{equation}
    f^*_\lambda(\bp)=\lim_{T\to\infty}\frac1T\int_0^Tf\big(\varphi_t(\bp)\big)e^{-\lambda t}\,\mathrm{d}t.
\end{equation}
Whenever the average exists and is nonzero, it is an eigenfunction with eigenvalue $\lambda$~\cite{MAUROY201319}. For an observable that vanishes at the steady state, the expansion~\eqref{eq:kme} gives
\begin{equation}
    f\big(\varphi_t(\bp)\big)=\big[\nabla f(\bpi)\cdot\bv_1\big]s_1(\bp)e^{\lambda_1t}+(\text{faster terms}).
\end{equation}
Multiplying by $e^{-\lambda_1t}$ turns the slow term into a constant, while every other term still decays; the time average retains the constant, and the transients contribute only $O(1/T)$. Hence
\begin{equation}
    f^*_{\lambda_1}(\bp)=\big[\nabla f(\bpi)\cdot\bv_1\big]s_1(\bp),
\end{equation}
from which $s_1(\bp)$ follows. In practice, one can integrate $\bp(t)$ until the dynamics is linear to machine precision and use $s_1(\bp)=\lim_{t\to\infty}e^{-\lambda_1t}\bvt_1\cdot(\bp(t)-\bpi)$, which follows from Eq.~\eqref{eq:kme} and the normalisation $\bvt_1\cdot\bv_j=\delta_{1j}$.

\section{Toy model: the autocatalytic cycle}\label{sec:model}

We recall the model of the main text. A molecule cycles through a resting form $X$, an active form $Y$ and a third form $Z$, $X\overset{a}{\to}Y\overset{b}{\to}Z\overset{c}{\to}X$, and the active form converts both inactive forms into itself, $X+Y\overset{d}{\to}2Y$ and $Z+Y\overset{d}{\to}2Y$. With $\bp=(x,y,z)$ the fractions of molecules in each form, mass-action kinetics gives
\begin{equation}
    \dot{\bp}=\mathsf{K}\bp-d\,y\,\bp,
    \qquad
    \mathsf{K}=\begin{pmatrix}
        -a & 0 & c \\
        a & d-b & 0 \\
        0 & b & -c
    \end{pmatrix}.
    \label{eq:model}
\end{equation}%

\subsection{Projective linearisation and exact Koopman eigenfunctions}
{Equation~\eqref{eq:model} is of the form $\dot{\bp}=\mathsf{K}\bp-(\mathbf{1}\cdot \mathsf{K}\bp)\bp$, since $\mathbf{1}\cdot \mathsf{K}\bp=d\,y$.} Let $\bm{z}(t)=e^{\mathsf{K}t}\bp(0)$ and $N=\mathbf{1}\cdot\bm{z}$. Then $\bp=\bm{z}/N$ obeys $\dot{\bp}=\mathsf{K}\bm{z}/N-\bm{z}(\mathbf{1}\cdot \mathsf{K}\bm{z})/N^2=\mathsf{K}\bp-(\mathbf{1}\cdot \mathsf{K}\bp)\bp$: the nonlinear dynamics is a linear flow that is normalised. The deviation $\bu=\bp-\bpi$ obeys
\begin{equation}
    \dot{\bu}=\mathsf{J}\bu-d\,u_y\,\bu,
    \qquad
    \mathsf{J}\bu=(\mathsf{K}-d\pi_y\mathsf{I})\bu-d\,u_y\bpi,
    \label{eq:spiral_deviation}
\end{equation}
with $\mathsf{J}$ the Jacobian at $\bpi$ and $\mathsf{I}$ the identity matrix. Projected onto the left eigenvectors $\bvt_j$ of $\mathsf{J}$, with eigenvalues $\lambda_j$ and $\bvt_j\cdot\bv_k=\delta_{jk}$, Eq.~\eqref{eq:spiral_deviation} gives $\frac{\mathrm{d}}{\mathrm{d}t}(\bvt_j\cdot\bu)=(\lambda_j-d\,u_y)\,\bvt_j\cdot\bu$. {The same factor governs $\bm{\kappa}\cdot\bp$, where $\bm{\kappa}$ is the left eigenvector of $\mathsf{K}$ that belongs to $\bpi$, $\bm{\kappa}^{\intercal}\mathsf{K}=d\pi_y\bm{\kappa}^{\intercal}$, normalised as $\bm{\kappa}\cdot\bpi=1$, i.e., by Eq.~\eqref{eq:model}, $\frac{\mathrm{d}}{\mathrm{d}t}(\bm{\kappa}\cdot\bp)=-d\,u_y\,\bm{\kappa}\cdot\bp$.} The ratio of the two therefore evolves linearly. Since $\bm{\kappa}\cdot\bp=1+\bm{\kappa}\cdot\bu$, this gives the exact Koopman eigenfunctions
\begin{equation}
    s_j(\bp)=\frac{\bvt_j\cdot\bu}{1+\bm{\kappa}\cdot\bu},
    \qquad
    s_j\big(\varphi_t(\bp)\big)=e^{\lambda_jt}s_j(\bp).
    \label{eq:spiral_koopman}
\end{equation}%
For two preparations, Eq.~\eqref{eq:spiral_koopman} gives the amplitude ratio of Eq.~\eqref{eq:qinf} as
\begin{equation}
    q_\infty=\frac{|s_1(\bp_h)|}{|s_1(\bp_w)|}=q_0\,\frac{1+\bm{\kappa}\cdot\bu_w}{1+\bm{\kappa}\cdot\bu_h},
    \qquad
    q_0=\frac{|\bvt_1\cdot\bu_h|}{|\bvt_1\cdot\bu_w|},
    \label{eq:spiral_qinf_general}
\end{equation}%
{where $q_0$ is the value predicted by the linearised dynamics.}

For a spiral, $\lambda_1=-\gamma+i\omega$ and $s_2=\bar s_1$, and inverting Eq.~\eqref{eq:spiral_koopman} gives the trajectory
\begin{equation}
    \bp(t)=\bpi+\frac{\mathrm{Re}[S(t)\bv_1]}{1-\mathrm{Re}[\chi S(t)]},
    \label{eq:spiral_exact_trajectory}
\end{equation}
with $S(t)=2s_1(\bp_0)e^{\lambda_1t}=e^{-\gamma(t+\tau)+i(\omega t+\theta)}$ and $\chi=\bm{\kappa}\cdot\bv_1=-d\,v_{1,y}/\lambda_1$. Since Lorenz heights are homogeneous in $\bp-\bpi$, the late-time form $\ell_x(\bp(t))\simeq e^{-\gamma(t+\tau)}H(x,\omega t+\theta)$ holds at all times up to the factor $1/(1-\mathrm{Re}[\chi S])\to1$, which gives the time at which the order of a pair reverses. For a node the same construction with the two real modes gives $\bp(t)=\bpi+\sum_jS_j\bv_j/(1-\sum_j\chi_jS_j)$, with $S_j=s_j(\bp_0)e^{\lambda_jt}$ and $\chi_j=\bm{\kappa}\cdot\bv_j$.

\subsection{Example: uniform steady state}
{Requiring $\mathsf{K}\bpi=\nu_1\bpi$ for $\bpi=(1,1,1)/3$ gives $c-a=\nu_1$, $a+d-b=\nu_1$, and $b-c=\nu_1$, hence $c=(a+b)/2$ and $d=3(b-a)/2$.} {With $b=1$ and $a=\varepsilon$, these are the rates}
{\begin{equation}
    c=\frac{1+\varepsilon}{2},
    \qquad
    d=\frac{3}{2}(1-\varepsilon),
    \qquad 0<\varepsilon\le1,
    \label{eq:spiral_rates}
\end{equation}%
{and $\nu_1=d\pi_y=(1-\varepsilon)/2$.} {A left eigenvector $\bm{\psi}$ of $\mathsf{K}$ with one of the other two eigenvalues, $\nu_2$ or $\nu_3$, obeys $\bm{\psi}\cdot\bpi=0$, so that Eq.~\eqref{eq:spiral_deviation} gives $\bm{\psi}^{\intercal}\mathsf{J}=(\nu_j-\nu_1)\bm{\psi}^{\intercal}$: the eigenvalues of $\mathsf{J}$ are $\lambda_{1,2}=\nu_{2,3}-\nu_1$.} With $\mathrm{tr}\,\mathsf{K}=-3\varepsilon$ and $\det \mathsf{K}=acd$, we find
\begin{equation}
        \lambda_{1,2} = -\frac{3}{4}(1+\varepsilon) \pm \frac{1}{4}\sqrt{1-14\varepsilon+\varepsilon^{2}},
    \label{eq:spiral_lambda}
\end{equation}
with $\gamma = -\operatorname{Re}\lambda_1$ and $\omega = \operatorname{Im}\lambda_1$. The steady state is therefore a stable node for $\varepsilon<\varepsilon_c=(2-\sqrt3)^2\simeq0.072$ and a stable spiral above, with frequency $\omega=\frac14\sqrt{14\varepsilon-1-\varepsilon^2}$; at $\varepsilon_c$ the two slow eigenvalues meet at $\lambda_c=-6+3\sqrt3$. The eigenvectors are
\begin{equation}
    \begin{aligned}
        \bv_1&=\big(-2\lambda_1-3-\varepsilon,\;2\lambda_1+2,\;1+\varepsilon\big),\\
        \bvt_1&=\big(2\lambda_1+2,\;-2\lambda_1-3-\varepsilon,\;1+\varepsilon\big)/N_1,
    \end{aligned}
    \label{eq:spiral_vectors}
\end{equation}
with $N_1=5\varepsilon^2+14\varepsilon-7-8(1-\varepsilon)\lambda_1$, and $\bm{\kappa}=3\big(2\varepsilon,1+\varepsilon,\varepsilon(1+\varepsilon)\big)/(1+4\varepsilon+\varepsilon^2)$. 

\subsection{Example pairs}
\begin{itemize}
    \item First pair: $\bp_h=(0,1,0)$ and $\bp_w=(\frac12,0,\frac12)$: \\
    
    For this pair, the deviations obey $\bu_w=-\frac12\bu_h$, so that the phase shift is $\Delta=\pi$ and the linearised amplitude is $q_0=2$. Since $1+\bm{\kappa}\cdot\bu=\bm{\kappa}\cdot\bp$, the factors in Eq.~\eqref{eq:spiral_qinf_general} are $1+\bm{\kappa}\cdot\bu_h=\kappa_y=3(1+\varepsilon)/(1+4\varepsilon+\varepsilon^2)>1$ and $1+\bm{\kappa}\cdot\bu_w=(\kappa_x+\kappa_z)/2=3\varepsilon(3+\varepsilon)/[2(1+4\varepsilon+\varepsilon^2)]<1$, and $q_\infty=q_0(\bm{\kappa}\cdot\bp_w)/(\bm{\kappa}\cdot\bp_h)=\varepsilon(3+\varepsilon)/(1+\varepsilon)$.

    The amplitude ratio $q_\infty$ equals $\frac12$ at $\varepsilon_{1/2}=(\sqrt{33}-5)/4\simeq0.186$ and $1$ at $\varepsilon_1=\sqrt2-1$. For the node, $q_\infty \leq r$, so the TMME is permanent throughout $0<\varepsilon<\varepsilon_c$. For the spiral, $\rho(\pi)=\frac12$ and $\bar\rho(\pi)=1$, so that the TMME is permanent for $\varepsilon<\varepsilon_{1/2}$, recurrent for $\varepsilon_{1/2}<\varepsilon<\varepsilon_1$, and absent beyond.

    At $\varepsilon=0.15$, the value used in the numerical spiral example in the main text Fig.~2, the amplitude ratio is $q_\infty=0.411$ and the reversal time is $t^*=0.757$, computed as the last root of $\max_{x\in X}[\ell_x(\bp_h(t))-\ell_x(\bp_w(t))]$, evaluated with Eq.~\eqref{eq:spiral_exact_trajectory}.

    \item Second pair: $\bp_h=(0,1,0)$ and $\bp_w=(0.8,0.1,0.1)$: \\

    This pair exhibits recurring Mpemba windows. The values $\Delta=0.766\pi$, $q_0=3.69$, $q_\infty=1.194$, $\rho(\Delta)=0.272$, and $\bar\rho(\Delta)=2.58$ follow from Eqs.~(5), (13), and (14) in the main text. The window condition holds on two phase intervals per period, i.e., every $\pi/\omega$.
\end{itemize}

On the line $\bp(y)=\bpi+U(-\frac12,1,-\frac12)$ through $\bpi$ of Fig.~2(c) in the main text, with $U=y-\frac13$, the Lorenz kink heights are $(U,U/2)$ for $U>0$ and $(|U|/2,|U|)$ for $U<0$. {A hot start $U_h=y_h-\frac13>0$ is therefore farther than a warm start $U_w=\frac13-y_w>0$ in every monotone iff $U_h\ge2U_w$, and not comparable for $U_w/2<U_h<2U_w$. Along the line, Eq.~\eqref{eq:spiral_koopman} gives $s_1=(\bvt_1\cdot\bm{e})\,U/(1+\eta U)$ with $\bm{e}=(-\frac12,1,-\frac12)$ and $\eta=\bm{\kappa}\cdot\bm{e}$, so that Eq.~\eqref{eq:node} for preparations on opposite sides reads $U_h/(1+\eta U_h)<rU_w/(1-\eta U_w)$, i.e., $U_h<rU_w/[1-\eta(1+r)U_w]$.} At $\varepsilon=0.05$, $r=\frac35$ and $\eta=2.43$. 

\bibliography{refs}